\documentclass[a4paper,11pt]{article}

\usepackage{jheppub}

\usepackage{amssymb,amsthm,mathtools}
\usepackage{microtype}
\usepackage{graphicx}
\usepackage{tikz}
\usepackage{booktabs}
\usetikzlibrary{arrows.meta}
\usetikzlibrary{patterns}

\hypersetup{
  hidelinks,
  pdftitle={A Single-Term Recursion for MHV Gravity Amplitudes},
  pdfsubject={}
}

\theoremstyle{definition}

\newcommand{\nm}{n{-}1}

\newcommand{\mk}{\mathsf}
\newcommand{\ab}[1]{\langle #1\rangle}
\newcommand{\sq}[1]{[#1]}
\newcommand{\lt}{\tilde\lambda}

\tikzset{
  blob/.style={circle, draw, thick, minimum size=1.1cm,
               preaction={fill=white}, pattern=north east lines},
  wv/.style={circle, draw, thick, fill=white, inner sep=0pt, minimum size=6pt},
  bv/.style={circle, draw, thick, fill=black, inner sep=0pt, minimum size=6pt},
  leg/.style={thick},   bvring/.style={circle, draw, thick, fill=white, inner sep=0pt, minimum size=12pt,
                 path picture={\fill[black] (path picture bounding box.center) circle (3pt);}},
}

\newcommand{\diagramOne}{%
\begin{tikzpicture}[baseline={([yshift=-0.5ex]current bounding box.center)}, scale=0.9]
  \coordinate (B)  at (0,0);
  \coordinate (W)  at (-0.45,1.15);   
  \coordinate (K)  at (0.45,1.15);    
  \draw[leg] (B) -- (W) -- (-0.85,1.75) node[above left=-3pt] {$\nm$};
  \draw[leg] (B) -- (K) -- (0.85,1.75)  node[above right=-3pt] {$n$};
  \draw[leg] (W) -- (K);
  \draw[leg] (B) -- (1.35,0.15)  node[right] {$1$};
  \draw[leg] (B) -- (1.05,-0.75) node[below right=-3pt] {$2$};
  \draw[leg] (B) -- (-1.35,-0.2) node[left] {$n{-}2$};
  \node[blob] at (B) {};
  \node[wv] at (W) {};
  \node[bv] at (K) {};
  \node at (0,-0.95) {$\cdots$};
\end{tikzpicture}}

\newcommand{\diagramTwo}{%
\begin{tikzpicture}[baseline={([yshift=-0.5ex]current bounding box.center)}, scale=0.9]
  \coordinate (B)   at (0,0);
  \coordinate (W1)  at (-0.85,1.05);  
  \coordinate (Klo) at (0.1,1.05);    
  \coordinate (Khi) at (0.1,1.8);     
  \coordinate (W2)  at (1.2,0.8);     
  \draw[leg] (B) -- (W1) -- (-1.3,1.6) node[above left=-3pt] {$\nm$};
  \draw[leg] (B) -- (Klo) -- (Khi) -- (0.1,2.4) node[above] {$n$};
  \draw[leg] (B) -- (W2) -- (1.85,0.8) node[right] {$1$};
  \draw[leg] (W1) -- (Klo);
  \draw[leg] (Khi) -- (W2);
  \draw[leg] (B) -- (1.1,-0.75)  node[below right=-3pt] {$2$};
  \draw[leg] (B) -- (-1.35,-0.2) node[left] {$n{-}2$};
  \node[blob] at (B) {};
  \node[wv] at (W1) {};
  \node[bv] at (Klo) {};
  \node[bv] at (Khi) {};
  \node[wv] at (W2) {};
  \node at (0,-0.95) {$\cdots$};
\end{tikzpicture}}

\newcommand{\diagramThree}{%
\begin{tikzpicture}[baseline={([yshift=-0.5ex]current bounding box.center)}, scale=0.9]
  \coordinate (B)  at (0,0);
  \coordinate (W1) at (-0.85,1.05);   
  \coordinate (K)  at (0.15,1.6);     
  \coordinate (W2) at (1.2,0.8);      
  \draw[leg] (B) -- (W1) -- (-1.3,1.6) node[above left=-3pt] {$\nm$};
  \draw[leg] (K) -- (0.15,2.3) node[above] {$n$};
  \draw[leg] (B) -- (W2) -- (1.85,0.8) node[right] {$1$};
  \draw[leg] (W1) -- (K);
  \draw[leg] (K) -- (W2);
  \draw[leg] (B) -- (1.1,-0.75)  node[below right=-3pt] {$2$};
  \draw[leg] (B) -- (-1.35,-0.2) node[left] {$n{-}2$};
  \node[blob] at (B) {};
  \node[wv] at (W1) {};
  \node[bv] at (K) {};
  \node[wv] at (W2) {};
  \node at (0,-0.95) {$\cdots$};
\end{tikzpicture}}

\newcommand{\diagramAll}{%
\begin{tikzpicture}[baseline={([yshift=-0.5ex]current bounding box.center)}, scale=0.9]
  \coordinate (B)   at (0,0);
  \coordinate (Wnm) at (-1.0,0.9);    
  \coordinate (W1)  at (1.0,0.9);     
  \coordinate (W2)  at (1.25,-0.35);  
  \coordinate (Wnt) at (-1.25,-0.35); 
  \coordinate (K1)  at (0,1.15);      
  \coordinate (K2)  at (0,1.75);      
  \coordinate (K3)  at (0,2.35);      
  \coordinate (K4)  at (0,3.55);      
  \draw[leg] (B) -- (K1) -- (K2) -- (K3) -- (0,2.7);
  \draw[leg] (0,3.2) -- (K4) -- (0,4.15) node[above] {$n$};
  \node at (0,2.95) {$\vdots$};
  \draw[leg] (B) -- (Wnm) -- (-1.55,1.45) node[above left=-0pt] {$\nm$};
  \draw[leg] (B) -- (W1)  -- (1.55,1.45)  node[above right=-3pt] {$1$};
  \draw[leg] (B) -- (W2)  -- (2.05,-0.6)  node[right] {$2$};
  \draw[leg] (B) -- (Wnt) -- (-2.05,-0.6) node[left] {$n{-}2$};
  \draw[leg] (K1) -- (Wnm);
  \draw[leg] (K2) -- (W1);
  \draw[leg] (K3) to[out=0,   in=60,  looseness=1.1] (W2);
  \draw[leg] (K4) to[out=180, in=120, looseness=1.1] (Wnt);
  \node at (0,-1.0) {$\cdots$};
  \node[blob] at (B) {};
  \foreach \p in {Wnm,W1,W2,Wnt} \node[wv] at (\p) {};
  \foreach \p in {K1,K2,K3,K4}   \node[bv] at (\p) {};
\end{tikzpicture}}

\newcommand{\diagramAllMerged}{%
\begin{tikzpicture}[baseline={([yshift=-0.5ex]current bounding box.center)}, scale=0.9]
  \coordinate (B)   at (0,0);
  \coordinate (Wnm) at (-1.0,0.9);    
  \coordinate (W1)  at (1.0,0.9);     
  \coordinate (W2)  at (1.25,-0.35);  
  \coordinate (Wnt) at (-1.25,-0.35); 
  \coordinate (K)   at (0,2.0);
  \draw[leg] (K) -- (0,2.75) node[above] {$n$};
  \draw[leg] (B) -- (Wnm) -- (-1.55,1.45) node[left=-1pt] {$\nm$};
  \draw[leg] (B) -- (W1)  -- (1.55,1.45)  node[above right=-3pt] {$1$};
  \draw[leg] (B) -- (W2)  -- (2.05,-0.6)  node[right] {$2$};
  \draw[leg] (B) -- (Wnt) -- (-2.05,-0.6) node[left] {$n{-}2$};
  \draw[leg] (K) -- (Wnm);
  \draw[leg] (K) -- (W1);
  \draw[leg] (K) to[out=10,  in=60,  looseness=1.2] (W2);
  \draw[leg] (K) to[out=170, in=120, looseness=1.2] (Wnt);
  \node at (0,-1.0) {$\cdots$};
  \node[blob] at (B) {};
  \foreach \p in {Wnm,W1,W2,Wnt} \node[wv] at (\p) {};
  \node[bvring] at (K) {};
\end{tikzpicture}}

\title{A Single-Term Recursion for MHV Gravity Amplitudes}

\author[a]{Freddy Cachazo}
\author[b]{and Hannah Day}

\affiliation[a]{Perimeter Institute for Theoretical Physics,
Waterloo, ON N2L 2Y5, Canada}

\affiliation[b]{The Fields Institute for Research in Mathematical Sciences, Toronto, ON M5T 3J1, Canada}

\emailAdd{fcachazo@pitp.ca}
\emailAdd{hday@fieldsinstitute.ca}

\abstract{We present a single-term recursion relation for tree-level MHV graviton amplitudes. It is obtained from a BCFW-like deformation, analogous to the one that constructs MHV Yang--Mills amplitudes from inverse-soft factors, in which the antiholomorphic spinors of all remaining particles are shifted along a direction that tames the large $z$ behavior. The direction is chosen so that the deformation acts on Hodges' matrix as a row operation, and the recursion is one step of Gaussian elimination. Comparing the exponentiated soft operator associated with this recursion with the one associated with Hodges' earlier recursion, we find an infinite family of differential operators, the central moments of the soft shift operators, that annihilate MHV amplitudes. We also apply the construction to single-trace Einstein--Yang--Mills amplitudes.
}

\begin{document}

\maketitle

\section{Introduction}

Tree-level maximally helicity violating (MHV) amplitudes in Yang--Mills theory and in Einstein gravity are the simplest non-vanishing amplitudes for generic momenta. Ever since the discovery of the Parke--Taylor formula \cite{Parke:1986gb},
\begin{equation}
\label{PT}
    A_n^{\rm MHV}(1^+,2^+,\ldots, p^-,\ldots, q^-,\ldots ,n^+)= \frac{\langle p~q\rangle^4}{\langle 1~2\rangle\langle 2~3\rangle\cdots \langle n~1\rangle},
\end{equation}
the beauty and simplicity of this structure have inspired many developments, such as twistor string theory \cite{Witten:2003nn}.

One of the most remarkable features of the Parke--Taylor formula is that it can be written as
\begin{equation}
\label{soft-factor-YM}
    A_n^{\rm MHV} =  S^{(n,+)}_{1,n-1}\, A_{n-1}^{\rm MHV}(1^+,2^+,\ldots, p^-,\ldots, q^-,\ldots ,(n-1)^+)
\end{equation}
with
\begin{equation}\label{soft-with-bdry}
    S^{(n,+)}_{1,n-1}:=\frac{\langle n-1~1\rangle}{\langle n-1~n\rangle\langle n~1\rangle},
\end{equation}
which is precisely the soft factor that appears when the positive-helicity gluon $n$ is taken soft. For MHV amplitudes \eqref{soft-factor-YM} is exact; for general amplitudes such a factorization only holds at leading order in a soft expansion.

Many formulas for MHV gravity amplitudes have been proposed, see e.g.\ \cite{Berends:1988zp,Bern:1998sv,Elvang:2007sg,Nguyen:2009jk,Cheung:2012jz,Guevara:2025tsm}, but the one that most closely resembles the Yang--Mills simplicity is Hodges' formula \cite{Hodges:2012ym}, 
\begin{equation}\label{Hodges}
    M_n^{\rm MHV}(1^+,2^+,\ldots, p^-,\ldots, q^-,\ldots ,n^+)=(-1)^{n+1}\langle p~q\rangle^8\, {\det}' \Phi ,
\end{equation}
where $\Phi$ is the $n\times n$ matrix with entries
\begin{equation}\label{Hodges-Matrix}
    \Phi_{ij}=\begin{cases}
  \dfrac{[i~j]}{\langle i~j\rangle} & \text{if } i \neq j, \\[2ex]
  -\displaystyle\sum_{k=1,k\neq i}^n\Phi_{i k}\frac{\langle k~x\rangle\langle k~y\rangle}{\langle i~x\rangle\langle i~y\rangle} & \text{if } i = j,
\end{cases}
\end{equation}
and
\begin{equation}\label{detprime}
    {\det}'\Phi=\frac{\det\Phi_{\rm red}}{(\ab{a~b}\ab{b~c}\ab{c~a})^2}.
\end{equation}
Here $\Phi_{\rm red}$ is obtained from $\Phi$ by deleting the rows and columns labelled $a$, $b$ and $c$. On the support of momentum conservation ${\det}'\Phi$ is independent of the choice of $\{a,b,c\}$ and of the reference spinors $\lambda_x$, $\lambda_y$. The sign $(-1)^{n+1}$ is the one of \cite{Hodges:2012ym}; it is required for the $n$- and $(n-1)$-point amplitudes to be related by Weinberg's soft theorem with the standard soft factor \eqref{Weinberg}, which equals $-\Phi_{nn}$.

In this note we prove a recursion formula for MHV gravity amplitudes that has exactly the same structure as the Yang--Mills formula \eqref{soft-factor-YM}, in a sense we make precise in Section~\ref{sec:gravity}. The new formula, \eqref{GR-Final}, takes the form
\begin{equation}
\label{soft-factor-GR}
    M_n^{\rm MHV} = {\cal S}^{(n,+)}\, M_{n-1}^{\rm MHV}({\hat 1}^+,{\hat 2}^+,\ldots, {\hat p}^-,\ldots, {\hat q}^-,\ldots ,\widehat{n-1}^+),
\end{equation}
with
\begin{equation}
  \widehat{\tilde\lambda}_i = \tilde\lambda_i-\frac{\Phi_{ni}}{\Phi_{nn}}\frac{\ab{i~r}}{\ab{n~r}} \tilde\lambda_n, \qquad i\in  \{1,2,\ldots , n-1\},
\end{equation}
where $\lambda_r$ is an arbitrary reference spinor.

The factor ${\cal S}^{(n,+)}=-\Phi_{nn}$ is, up to a sign, a diagonal entry of Hodges' matrix, and it coincides with the leading soft factor of graviton $n$. The $(n-1)$-graviton amplitude is evaluated on deformed kinematics coming from a BCFW-like construction \cite{Britto:2004ap,Britto:2005fq,Risager:2005vk,Elvang:2008vz}, in which only the antiholomorphic spinors of all remaining particles are shifted.

This paper is organized as follows. In Section~\ref{sec:YM} we review the BCFW-like derivation of \eqref{soft-factor-YM}. In Section~\ref{sec:gravity} we introduce the analogous deformation for gravity, find the direction (the ``Gaussian direction'') along which the deformed amplitude only has a pole at $z=1$, derive \eqref{soft-factor-GR}, and show that iterating it amounts to Gaussian elimination of Hodges' matrix. In Section~\ref{sec:moments} we compare the exponentiated soft operator associated with the new recursion with the one associated with Hodges' earlier recursion \cite{Hodges:2011wm}, and derive an infinite family of differential operators that annihilate MHV amplitudes. In Section~\ref{sec:EYM} we apply the construction to single-trace Einstein--Yang--Mills amplitudes, and we conclude with a discussion and future directions in Section~\ref{sec:discussion}. The future directions include an extension to non-MHV sectors and an on-shell diagram construction.

\section{Review of the MHV Yang--Mills Construction}\label{sec:YM}

Consider a colour-ordered MHV amplitude of gluons and deform the particle momenta as
\begin{equation}\label{YM-Deformation}
\begin{aligned}
  \tilde\lambda_1(z) & = \tilde\lambda_1+z\, c_1 \tilde\lambda_n,\\
  \tilde\lambda_{n-1}(z) & = \tilde\lambda_{n-1}+z\, c_{n-1} \tilde\lambda_n,\\
  \lambda_n(z) & = (1-z)\lambda_n. 
\end{aligned}
\end{equation}
Particle $n$ is deformed in such a way that at $z=1$ it becomes soft. The only other particles that are deformed are its colour neighbours $1$ and $n-1$. Requiring that the deformed momenta satisfy momentum conservation, $c_1\lambda_1+c_{n-1}\lambda_{n-1}=\lambda_n$, fixes
\begin{equation}
    c_1 = \frac{\langle n-1~n\rangle}{\langle n-1~1\rangle}, \qquad c_{n-1} = \frac{\langle 1~n\rangle}{\langle 1~n-1\rangle}.
\end{equation}
Evaluating the MHV amplitude on the deformed kinematics defines a function $A_n^{\rm MHV}(z)$, and
\begin{equation}\label{YM-contour}
    A_n^{\rm MHV}(0)=\frac{1}{2\pi i}\oint_{|z|=\epsilon} \frac{dz}{z}\, (1-z)\,A_n^{\rm MHV}(z). 
\end{equation}
The deformation \eqref{YM-Deformation} does not seem well suited to ensuring good behaviour of $A_n^{\rm MHV}(z)$ at infinity. However, Ward identities relate the amplitude of interest to one in which particles $1$ and $n-1$ have negative helicity and all others positive, and with this helicity assignment $A_n^{\rm MHV}(z)={\cal O}(1/z^2)$ as $z\to \infty$. (In fact, since an MHV amplitude depends only on holomorphic spinors, $A_n^{\rm MHV}(z)=A_n^{\rm MHV}(0)/(1-z)^2$ exactly.) Deforming the contour in \eqref{YM-contour}, the only other singularity is at $z=1$, where $A_n^{\rm MHV}(z)={\cal O}((1-z)^{-2})$. The factor $(1-z)$ in \eqref{YM-contour} turns it into a simple pole, whose residue is fixed by the leading soft theorem, and one finds
\begin{equation}
     A_n^{\rm MHV}(0)=\frac{\langle n-1~1\rangle}{\langle n-1~n\rangle\langle n~1\rangle}\, A_{n-1}^{\rm MHV}(\hat 1^+,2^+,\ldots, p^-,\ldots, q^-,\ldots ,\widehat{n-1}^+),
\end{equation}
where the hatted labels denote momenta given by \eqref{YM-Deformation} at $z=1$.

This is a recursion relation among physical amplitudes, since the $(n-1)$-gluon amplitude is evaluated on physical kinematics: all momenta are on-shell and momentum is conserved. In the next section we show that this argument can be generalized to graviton amplitudes.

\section{MHV Gravity Recursion}\label{sec:gravity}

Since there is no colour ordering for gravitons, we allow all particles $i\in \{1,2,\ldots , n-1\}$ to be deformed. We use labels $a,b,c$ for all particles and $i,j,k$ for particles other than $n$.

Consider the MHV graviton amplitude and the BCFW-like deformation
\begin{equation}\label{BCFW-Ex}
\begin{aligned}
  \tilde\lambda_i(z) & = \tilde\lambda_i+z\, c_i \tilde\lambda_n, \qquad i\in  \{1,2,\ldots , n-1\},\\
  \lambda_n(z) & = (1-z)\lambda_n. 
\end{aligned}
\end{equation}
Requiring that the deformed momenta satisfy momentum conservation imposes two constraints on the $n-1$ parameters $c_i$,
\begin{equation}\label{GR-momcons}
    \sum_{i=1}^{n-1}c_i\lambda_i = \lambda_n.
\end{equation}
Evaluating the MHV amplitude on the deformed kinematics defines $M_n^{\rm MHV}(z)$, and
\begin{equation}\label{GR-contour}
    M_n^{\rm MHV}(0)=\frac{1}{2\pi i}\oint_{|z|=\epsilon} \frac{dz}{z} (1-z)^2 M_n^{\rm MHV}(z). 
\end{equation}
This is the point at which following the same steps as in the Yang--Mills case leads to a roadblock. In the MHV sector only two gravitons have negative helicity, while the deformation \eqref{BCFW-Ex} shifts $n-1$ antiholomorphic spinors, so for generic values of the $c_i$ one cannot expect good behaviour at large $z$. Indeed, using Hodges' formula it is easy to show (see Section~\ref{sec:Gaussian}) that
\begin{equation}\label{Pn-4}
    M_n^{\rm MHV}(z) =\frac{P_{n-4}(z)}{(1-z)^3},
\end{equation}
with $P_{n-4}(z)$ a polynomial in $z$ of degree $n-4$, so that for generic $c_i$ the deformed amplitude grows as $z^{n-7}$ for large $z$.

It is tempting to use the freedom in the $c_i$ to set the $z$-dependent coefficients of $P_{n-4}(z)$ to zero. After imposing \eqref{GR-momcons} there are $(n-1)-2=n-3$ free parameters, while $P_{n-4}(z)$ has $n-4$ $z$-dependent coefficients. So, in principle, one can set them all to zero and still be left with one free parameter. Even writing these $n-4$ equations explicitly for general $n$ is daunting, let alone solving them for the $c_i$. Below we present a method, based on the structure of the amplitude as a determinant, that determines the $c_i$ in a straightforward manner.

Let us first discuss the consequences of finding such values of the $c_i$. In that case the deformed amplitude takes the form $M_n^{\rm MHV}(z) =P_{n-4}(0)/(1-z)^3$: it vanishes as $z^{-3}$ for $z\to \infty$ and has a single pole, of order three, at $z=1$. The integrand in \eqref{GR-contour} then has a simple pole at $z=1$, where particle $n$ becomes soft, and its residue is fixed by Weinberg's soft theorem. One obtains the surprisingly simple result
\begin{equation}\label{GR-Final}
    M^{\rm MHV}_n(0) =  {\cal S}^{(n,+)}\, M_{n-1}^{\rm MHV}({\hat 1}^+,{\hat 2}^+,\ldots, {\hat p}^-,\ldots, {\hat q}^-,\ldots ,\widehat{n-1}^+),
\end{equation}
where
\begin{equation}\label{Weinberg}
   {\cal S}^{(n,+)} =  \sum_{i=1}^{n-1}\frac{[n~i]}{\langle n~i\rangle} \frac{\langle i~x\rangle\langle i~y\rangle}{\langle n~x\rangle\langle n~y\rangle}=-\Phi_{nn}.
\end{equation}
The deformed spinors entering the recursion \eqref{GR-Final} are
\begin{equation}\label{deformation}
  \widehat{\tilde\lambda}_i = \tilde\lambda_i+c_i \tilde\lambda_n, \qquad i\in  \{1,2,\ldots , n-1\},
\end{equation}
with
\begin{equation}\label{magic-c}
    c_i = -\frac{\Phi_{ni}}{\Phi_{nn}}\frac{\ab{i~r}}{\ab{n~r}},
\end{equation}
where $\Phi_{ab}$ are the entries of Hodges' matrix \eqref{Hodges-Matrix} and $\lambda_r$ is a reference spinor that parametrizes the one free parameter left over in the counting above.

\subsection{The Gaussian Direction}\label{sec:Gaussian}

In this subsection we derive the direction, i.e.\ the values of the $c_i$, along which the deformed amplitude decays as $z^{-3}$ at large $z$. We call it the Gaussian direction, for reasons that will become apparent in the derivation.

Our starting point is Hodges' matrix \eqref{Hodges-Matrix}, written with the labels split into $i,j\in \{ 1,2,\ldots ,n-1\}$ and $n$,
\begin{equation}
\begin{aligned}
    \Phi_{ij}&=\frac{\sq{i~j}}{\ab{i~j}}, \qquad i\neq j,\\
    \Phi_{ii}&=-\sum_{k=1,k\neq i}^{n-1} \frac{\sq{i~k}\ab{k~x}\ab{k~y}}{\ab{i~k}\ab{i~x}\ab{i~y}} - \frac{\sq{i~n}\ab{n~x}\ab{n~y}}{\ab{i~n}\ab{i~x}\ab{i~y}}, \\
    \Phi_{in}&=\Phi_{ni}=\frac{\sq{i~n}}{\ab{i~n}}, \\
    \Phi_{nn}&= -\sum_{k=1}^{n-1} \frac{\sq{n~k}\ab{k~x}\ab{k~y}}{\ab{n~k}\ab{n~x}\ab{n~y}}.
\end{aligned}
\end{equation}
The key to finding the Gaussian direction is to exploit properties of the determinant in \eqref{detprime}. We choose the three deleted rows and columns $\{a,b,c\}$ such that none of them is $n$; then the prefactor $(\ab{a~b}\ab{b~c}\ab{c~a})^{-2}$ is not affected by the deformation.

Under \eqref{BCFW-Ex} one has $[i~j]\to[i~j]+z(c_i[n~j]+c_j[i~n])$ (using $[n~n]=0$), while $[i~n]$ is unchanged and $\ab{i~n}\to(1-z)\ab{i~n}$. Hence
\begin{align}
    \Phi_{ij}(z)&=\Phi_{ij}+\frac{z}{\ab{i~j}}(c_i\sq{n~j}+c_j\sq{i~n}), \qquad i\neq j,\\
    \Phi_{in}(z)&=\Phi_{ni}(z)=\frac{1}{1-z}\,\Phi_{in},\\
    \Phi_{ii}(z)&=\Phi_{ii}+\frac{z}{\ab{i~x}\ab{i~y}}\Big(\Phi_{in}\ab{n~x}\ab{n~y}-\sum_{k\neq n,i}(c_i\sq{n~k}+c_k\sq{i~n})\frac{\ab{k~x}\ab{k~y}}{\ab{i~k}}\Big),\\
    \Phi_{nn}(z)&=\frac{1}{(1-z)^3}\,\Phi_{nn}.
\end{align}
Factoring $1/(1-z)$ out of the $n$-th row and $1/(1-z)^2$ out of the $n$-th column of $\Phi_{\rm red}(z)$\footnote{This is why we do not delete the row and column labelled $n$.} gives
\begin{equation}
    \det\Phi_{\text{red}}(z)=\frac{1}{(1-z)^3}\det\varphi_{\text{red}}(z),
\end{equation}
where
\begin{align}
    \varphi_{ij}(z)&=\Phi_{ij}+\frac{z}{\ab{i~j}}(c_i\sq{n~j}+c_j\sq{i~n}), \qquad i\neq j, \label{eq:phi_ij}\\
    \varphi_{in}(z)&=(1-z)\Phi_{in}, \label{eq:phi_in}\\
    \varphi_{ni}(z)&=\Phi_{ni},\\
    \varphi_{ii}(z)&=\Phi_{ii}+\frac{z}{\ab{i~x}\ab{i~y}}\Big(\Phi_{in}\ab{n~x}\ab{n~y}-\sum_{k\neq n,i}(c_i\sq{n~k}+c_k\sq{i~n})\frac{\ab{k~x}\ab{k~y}}{\ab{i~k}}\Big),\label{eq:phi_ii}\\
    \varphi_{nn}(z)&=\Phi_{nn}.
\end{align}
All entries of $\varphi_{\rm red}(z)$ are at most linear in $z$, and its $n$-th row is $z$-independent. Since $\varphi_{\rm red}$ is an $(n-3)\times(n-3)$ matrix, $\det\varphi_{\rm red}(z)$ is a polynomial of degree at most $n-4$, which proves \eqref{Pn-4}.

Next, we impose that, for every $i\neq n$, the deformed $i$-th row equals the undeformed $i$-th row plus $z$ times a multiple of the $n$-th row,
\begin{equation}
    \varphi_{ia}(z)=\varphi_{ia}(0)+z\,d_i\,\varphi_{na}\qquad \text{for all columns $a$ of } \varphi_{\rm red}.\label{eq:row_inv}
\end{equation}
It is not clear a priori that the deformation \eqref{BCFW-Ex} can be tuned to produce this effect, but this is exactly the fact we show below.

Comparing \eqref{eq:row_inv} for $a=n$ with \eqref{eq:phi_in} gives $-z\Phi_{in}=z\,d_i\Phi_{nn}$, so
\begin{equation}
    d_i=-\frac{\Phi_{in}}{\Phi_{nn}}.\label{eq:d}
\end{equation}
Comparing \eqref{eq:row_inv} for $a=j\neq i$ with \eqref{eq:phi_ij} gives
\begin{equation}
    \frac{z}{\ab{i~j}}(c_i\sq{n~j}+c_j\sq{i~n})=z\,d_i\Phi_{nj}=-z\frac{\Phi_{in}}{\Phi_{nn}}\Phi_{nj}\label{eq:intermediate}
\end{equation}
so that
\begin{equation}
    \Phi_{nn}(c_i\sq{n~j}+c_j\sq{i~n})=-\ab{i~j}\frac{\sq{i~n}\sq{j~n}}{\ab{i~n}\ab{j~n}},
\end{equation}
or, dividing by $[i~n][j~n]$,
\begin{equation}\label{almost_there}
    \Phi_{nn}\left(-\frac{c_i}{[i~n]}+\frac{c_j}{[j~n]}\right)=-\frac{\ab{i~j}}{\ab{i~n}\ab{j~n}}.
\end{equation}
A partial-fraction decomposition of the right-hand side requires a reference spinor $\lambda_r$. By the Schouten identity,
\begin{equation}
    \frac{\ab{i~j}}{\ab{i~n}\ab{j~n}}=\frac{\ab{i~j}\ab{n~r}}{\ab{i~n}\ab{j~n}\ab{n~r}}=\frac{\ab{i~n}\ab{j~r}-\ab{j~n}\ab{i~r}}{\ab{i~n}\ab{j~n}\ab{n~r}}=\frac{\ab{j~r}}{\ab{j~n}\ab{n~r}}-\frac{\ab{i~r}}{\ab{i~n}\ab{n~r}},
\end{equation}
so both sides of \eqref{almost_there} are now a function of $j$ minus the same function of $i$. Matching them gives, for all $k\in \{1,2,\ldots , n-1\}$,
\begin{equation}\label{G-choice}
    c_k = -\frac{\Phi_{nk}}{\Phi_{nn}}\frac{\ab{k~r}}{\ab{n~r}}.
\end{equation}
The most general solution adds $\kappa\,[k~n]/\Phi_{nn}$ to $c_k$, with $\kappa$ independent of $k$. This is equivalent to a change of reference spinor, since
\begin{equation}
    c_k\big|_{r}-c_k\big|_{r'}=\frac{[n~k]\ab{r~r'}}{\Phi_{nn}\ab{n~r}\ab{n~r'}},
\end{equation}
so the one-parameter family of solutions anticipated by the counting above is parametrized by $\lambda_r$. In Section~\ref{sec:explicit} we show that \eqref{G-choice} satisfies momentum conservation \eqref{GR-momcons} for any $\lambda_r$.

Finally, we must check the diagonal entries. Using \eqref{eq:intermediate} in \eqref{eq:phi_ii} we get
\begin{equation}
\begin{aligned}
    \varphi_{ii}(z)&=\Phi_{ii}+\frac{z}{\ab{i~x}\ab{i~y}}\Big(\Phi_{in}\ab{n~x}\ab{n~y}+\sum_{k\neq n,i}\frac{\Phi_{in}}{\Phi_{nn}}\Phi_{nk}\ab{k~x}\ab{k~y}\Big)\\
    &= \Phi_{ii}+\frac{z}{\ab{i~x}\ab{i~y}}\frac{\Phi_{in}}{\Phi_{nn}}\Big(\Phi_{nn}\ab{n~x}\ab{n~y}+\sum_{k\neq n,i}\Phi_{nk}\ab{k~x}\ab{k~y}\Big).
\end{aligned}
\end{equation}
Since, by the definition of $\Phi_{nn}$,
\begin{equation}
    \Phi_{nn}\ab{n~x}\ab{n~y}+\sum_{k\neq n}\Phi_{nk}\ab{k~x}\ab{k~y}=0,
\end{equation}
the bracket equals $-\Phi_{ni}\ab{i~x}\ab{i~y}$, and
\begin{equation}
    \varphi_{ii}(z)=\Phi_{ii}-z\frac{\Phi_{in}}{\Phi_{nn}}\Phi_{ni},
\end{equation}
which is \eqref{eq:row_inv} for $a=i$.

We conclude that under the deformation \eqref{BCFW-Ex} with the choice \eqref{G-choice} the relation \eqref{eq:row_inv} holds for every row $i\neq n$. The deformation therefore acts on $\varphi_{\rm red}$ as a row operation, which leaves its determinant invariant: $\det\varphi_{\rm red}(z)$ is $z$-independent and $M_n^{\rm MHV}(z)=M_n^{\rm MHV}(0)/(1-z)^3$. Moreover, the form of $\varphi(z)$ singles out the value $z=1$, at which the $n$-th column vanishes except for its diagonal entry. This is exactly what Gaussian elimination achieves, and expanding along the $n$-th column we get
\begin{equation}\label{det-recursion}
    {\det}'\Phi = {\det}'\varphi(1) = \Phi_{nn}\, {\det}'\widehat{\Phi}_{n-1},
\end{equation}
where ${\det}'\varphi$ is defined as in \eqref{detprime} and
\begin{equation}
    \widehat{\Phi}_{n-1} = \Phi_{n-1}({\hat 1}^+,{\hat 2}^+,\ldots, {\hat p}^-,\ldots, {\hat q}^-,\ldots ,\widehat{n-1}^+)
\end{equation}
is Hodges' matrix for $n-1$ gravitons with momenta given by \eqref{BCFW-Ex} at $z=1$. That the remaining block of $\varphi(1)$, including its diagonal, is precisely $\widehat{\Phi}_{n-1}$ is shown in Section~\ref{sec:explicit}. Using \eqref{Hodges} and $(-1)^{n+1}=-(-1)^{n}$, we arrive at
\begin{equation}\label{GR-Final-V2}
    M^{\rm MHV}_n =  -\Phi_{nn}\, M_{n-1}^{\rm MHV}({\hat 1}^+,{\hat 2}^+,\ldots, {\hat p}^-,\ldots, {\hat q}^-,\ldots ,\widehat{n-1}^+),
\end{equation}
in agreement with \eqref{GR-Final} and \eqref{Weinberg}. Had we not singled out $z=1$ as a convenient choice, the contour argument based on \eqref{GR-contour} would have led to the same result, since the only pole of the integrand away from the origin is at $z=1$.

\subsection{Explicit Recursion of Hodges' Determinant}\label{sec:explicit}

As a consistency check, it is useful to show explicitly that Hodges' determinant can be evaluated recursively in a self-similar manner. Deleting rows and columns to obtain the reduced matrix and eliminating a particle through the Schur complement commute, as long as the eliminated particle is not one of the deleted ones, so we can work with the full matrix $\Phi$ until the very end. Writing
\begin{equation}
    \Phi^{(n)}=
    \begin{pmatrix}
        \Phi_{ij} & \Phi_{in} \\ \Phi_{nj} & \Phi_{nn}
    \end{pmatrix},
\end{equation}
the Schur complement of $\Phi_{nn}$ has entries
\begin{equation}
    S_{ij} = \Phi_{ij}-\frac{\Phi_{in}\Phi_{nj}}{\Phi_{nn}}=\frac{1}{\ab{i~j}}\left([i~j]-\frac{\Phi_{in}}{\Phi_{nn}}\frac{\ab{i~j}}{\ab{n~j}}[n~j]\right)\quad (i\neq j).
\end{equation}
We want to identify $S$ with Hodges' matrix for $n-1$ particles on shifted kinematics. The form of $S_{ij}$ suggests defining
\begin{equation}
    \widehat{\tilde{\lambda}}_i=\tilde\lambda_i-\frac{\Phi_{in}}{\Phi_{nn}}\frac{\langle i~r\rangle}{\langle n~r\rangle}\tilde\lambda_n,\label{eq:spinor_shift}
\end{equation}
where $\lambda_r$ is a reference spinor, which is precisely \eqref{deformation}. Then, for $i\neq j$,
\begin{equation}
    \frac{[\hat{i}~\hat{j}]}{\ab{i~j}} = \frac{[i~j]}{\ab{i~j}} - \frac{\Phi_{jn}}{\Phi_{nn}}\frac{\ab{j~r}}{\ab{n~r}}\frac{[i~n]}{\ab{i~j}}-\frac{\Phi_{in}}{\Phi_{nn}}\frac{\ab{i~r}}{\ab{n~r}}\frac{[n~j]}{\ab{i~j}} 
    = \Phi_{ij} - \frac{\Phi_{in}\Phi_{nj}}{\Phi_{nn}} = S_{ij},
\end{equation}
where the second equality uses $[i~n]=\Phi_{in}\ab{i~n}$, $[n~j]=\Phi_{nj}\ab{n~j}$ and the Schouten identity $\ab{i~n}\ab{j~r}+\ab{i~r}\ab{n~j}=\ab{i~j}\ab{n~r}$. For the diagonal entries,
\begin{equation}
\begin{aligned}
    -\sum_{k< n,k\neq i} \frac{\sq{\hat{i}~\hat{k}}\ab{k~x}\ab{k~y}}{\ab{i~k}\ab{i~x}\ab{i~y}} 
    &=-\sum_{k<n,k\neq i} \left(\Phi_{ik} - \frac{\Phi_{in}\Phi_{nk}}{\Phi_{nn}}\right)\frac{\ab{k~x}\ab{k~y}}{\ab{i~x}\ab{i~y}} \\
    &=\Phi_{ii} + \Phi_{in}\frac{\ab{n~x}\ab{n~y}}{\ab{i~x}\ab{i~y}}+\frac{\Phi_{in}}{\Phi_{nn}}\frac{\ab{n~x}\ab{n~y}}{\ab{i~x}\ab{i~y}} \left(-\Phi_{nn}-\Phi_{in}\frac{\ab{i~x}\ab{i~y}}{
    \ab{n~x}\ab{n~y}}\right) \\
    &=\Phi_{ii}-\frac{\Phi_{in}^2}{\Phi_{nn}}=S_{ii},
\end{aligned}
\end{equation}
where in the second line we used $\sum_{k\neq n}\Phi_{nk}\ab{k~x}\ab{k~y}=-\Phi_{nn}\ab{n~x}\ab{n~y}$, which follows from the definition of $\Phi_{nn}$. Thus the Schur complement
\begin{align}
    S_{ij}&=\frac{[\hat{i}~\hat{j}]}{\ab{i~j}}, \qquad i\neq j, \\
    S_{ii}&=-\sum_{k< n,k\neq i} \frac{\sq{\hat{i}~\hat{k}}\ab{k~x}\ab{k~y}}{\ab{i~k}\ab{i~x}\ab{i~y}}
\end{align}
matches the form of the original Hodges' matrix \eqref{Hodges-Matrix} but with shifted kinematics.

To see that $S$ is indeed Hodges' matrix of an $(n-1)$-point amplitude, we must check momentum conservation. We start from the null-vector identity of the full Hodges matrix applied to row $n$,
\begin{equation}
\sum_{a=1}^{n}\Phi_{na}\lambda_a^\alpha\lambda_a^\beta=0,
\end{equation}
which follows from the definition of $\Phi_{nn}$ and its independence of the reference spinors. Contracting one of the free indices with $\lambda_r$, this can be rearranged as
\begin{equation}
    \sum_{i<n}\frac{\Phi_{in}}{\Phi_{nn}}\frac{\ab{i~r}}{\ab{n~r}}\lambda_i=-\lambda_n.
\end{equation}
Combining this with \eqref{eq:spinor_shift}, we find that the total momentum is
\begin{equation}
    \sum_{i<n}\lambda_i\widehat{\tilde{\lambda}}_i =\sum_{i<n}\lambda_i\tilde{\lambda}_i-\sum_{i<n}\frac{\Phi_{in}}{\Phi_{nn}}\frac{\ab{i~r}}{\ab{n~r}}\lambda_i\tilde{\lambda}_n=-\lambda_n\tilde{\lambda}_n+\lambda_n\tilde{\lambda}_n=0.
\end{equation}
Thus momentum is conserved without the $n$-th particle, as long as the remaining $n-1$ spinors are shifted according to \eqref{eq:spinor_shift}. Let $\Phi^{(m)}$ denote the matrix obtained after particles $n,n-1,\ldots,m+1$ have been eliminated, and $H_m$ the corresponding reduced matrix, obtained by deleting the rows and columns labelled $1,2,3$. The full recursion reads
\begin{align}
    d_m &= \Phi_{mm}^{(m)},\\
    \tilde\lambda_i^{(m-1)}&=\tilde\lambda_i^{(m)}-\frac{\Phi_{im}^{(m)}}{d_m}\frac{\langle i\,r\rangle}{\langle m\,r\rangle}\tilde\lambda_m^{(m)},\\
    \Phi_{ij}^{(m-1)}&=\Phi_{ij}^{(m)}-\frac{\Phi_{im}^{(m)}\Phi_{mj}^{(m)}}{d_m},\\
    \det H_m &= d_m \det H_{m-1}.
\end{align}
Iterating down to three particles, for which $H_3$ is empty,
\begin{equation}
    \det H_n = \prod_{m=4}^n d_m, \qquad
    M_n^{\rm MHV}=\frac{\ab{p~q}^8}{(\ab{1~2}\ab{2~3}\ab{3~1})^2}\prod_{m=4}^{n}{\cal S}^{(m)},
\end{equation}
where ${\cal S}^{(m)}=-d_m$ is the leading soft factor of particle $m$ evaluated on the kinematics produced by the previous steps, and we used $(-1)^{n+1}=(-1)^{n-3}$.

A convenient by-product of this recursion is that it reduces the computational cost of evaluating Hodges' formula from $\mathcal{O}(n^3)$, for standard Gaussian elimination, to $\mathcal{O}(n^2)$. Gaussian elimination explicitly updates every entry of the matrix, at a cost of $\mathcal{O}(m^2)$ per elimination and a total cost of
\begin{equation}
    \sum_{m=1}^n\mathcal{O}(m^2)=\mathcal{O}(n^3).
\end{equation}
However, Hodges' matrix has a special structure that allows it to be encoded in the spinors $\lambda_i$, which are not updated, the two arrays $\tilde{\lambda}_i^{(m)\dot{\alpha}}$, $\dot{\alpha}=1,2$, and its diagonal entries $\Phi^{(m)}_{ii}$. Matrices with this kind of displacement structure are known as Cauchy-like, or Trummer-like, matrices \cite{poloni2010note}. 
Updating these data costs only $\mathcal{O}(m)$ per elimination, for a total cost of
\begin{equation}
    \sum_{m=1}^n\mathcal{O}(m)=\mathcal{O}(n^2).
\end{equation}

\section{Exponentiated Soft Operators and Moment Operators}\label{sec:moments}

In this section, we rewrite our recursion relation as the action of an exponentiated soft-operator and compare it to the one already in the literature (see e.g. \cite{He:2014bga}). Requiring that the two operators acting on the $(n-1)$-particle amplitude produce the same $n$-point amplitude leads to an infinite number of differential operators that annihilate the MHV graviton amplitudes. 

Let us start with the recursion introduced by Hodges \cite{Hodges:2011wm}, which was in fact the motivation for his determinant formula. In the normalization \eqref{Hodges} it reads
\begin{equation}\label{Recusion-Hodges}
    M^{\rm MHV}_n = \sum_{p=3}^{n-1} \frac{[p~n]}{\langle p~n\rangle} \frac{\langle 1~p\rangle\langle 2~p\rangle}{\langle 1~n\rangle\langle 2~n\rangle} M^{\rm MHV}_{n-1}(\hat{1},2,3, \ldots ,\hat{p},\ldots ,n-1)\,,
\end{equation}
where the hatted spinors are
\begin{equation}
    \widehat{\tilde\lambda}_1 = \tilde\lambda_1 + \frac{\langle n~p\rangle}{\langle 1~p\rangle}\tilde\lambda_n, \qquad \widehat{\tilde\lambda}_p = \tilde\lambda_p + \frac{\langle n~1\rangle}{\langle p~1\rangle}\tilde\lambda_n.
\end{equation}
This recursion is a sum over deformed $(n-1)$-graviton amplitudes. Each amplitude is deformed in a different way and multiplied by a different term of the leading soft factor, written with reference spinors $\lambda_x=\lambda_1$ and $\lambda_y=\lambda_2$.

Our recursion \eqref{GR-Final-V2} replaces the sum over terms, each of which deforms only two particles, by a single term in which all particles are deformed. In the soft limit $\lambda_n \to \epsilon\, \lambda_n$ the deformations in both recursions drop out, since the shifts are ${\cal O}(\epsilon)$, and both give the leading soft theorem
\begin{equation}
    M^{\rm MHV}_n = \frac{1}{\epsilon^3}\sum_{k=1}^{n-1} \frac{[n~k]}{\langle n~k\rangle} \frac{\langle k~x\rangle\langle k~y\rangle}{\langle n~x\rangle\langle n~y\rangle} M^{\rm MHV}_{n-1}(1,2,3,\ldots ,n-1)\, + {\cal O}(\epsilon^{-2}).
\end{equation}
Both recursions hint at a more general soft theorem, in which the deformations are introduced via ``translation'' operators acting on the antiholomorphic spinors.

Indeed, there is a natural extension of the Cachazo--Strominger subleading soft theorems \cite{Cachazo:2014fwa}, applicable to MHV amplitudes \cite{He:2014bga}, which is directly connected to \eqref{Recusion-Hodges},
\begin{equation}\label{oldD}
   {\cal M}^{\rm MHV}_n =  \sum_{i=1}^{n-2}  \frac{[n~i]}{\langle n~i\rangle}\frac{\langle n-1~i\rangle^2}{\langle n-1~n\rangle^2} \, e^{\left( \frac{\langle n~n-1\rangle}{\langle i~n-1\rangle} \tilde{\lambda}_n \cdot \frac{\partial}{\partial \tilde{\lambda}_i} + \frac{\langle n~i\rangle}{\langle n-1~i\rangle} \tilde{\lambda}_n \cdot \frac{\partial}{\partial \tilde{\lambda}_{n-1}} \right)} {\cal M}^{\rm MHV}_{n-1}(1,2,\ldots, n-1).
\end{equation}
Here the stripped amplitudes $M_n$ (amplitudes without the momentum-conserving delta function) used so far have been replaced by full amplitudes ${\cal M}_n$. This is done so that the undeformed ${\cal M}^{\rm MHV}_n$ and ${\cal M}^{\rm MHV}_{n-1}$ can appear in the same formula. Also note that in the standard derivation of \eqref{oldD} the reference spinors $\lambda_x$ and $\lambda_y$ that appear in the general soft factor are both set to $\lambda_{n-1}$.

We now discuss the exponentiated soft formula directly connected to the new recursion relation,
\begin{equation}\label{newD}
   {\cal M}^{\rm MHV}_n =  \left(\sum_{i=1}^{n-1}\frac{[n~i]}{\langle n~i\rangle} \frac{\langle i~x\rangle\langle i~y\rangle}{\langle n~x\rangle\langle n~y\rangle}\right) \, e^{-\sum_{j=1}^{n-1} \frac{\Phi_{nj}}{\Phi_{nn}}\frac{\langle j~r\rangle}{\langle n~r\rangle} \tilde{\lambda}_n \cdot \frac{\partial}{\partial \tilde{\lambda}_j}} {\cal M}^{\rm MHV}_{n-1}(1,2,\ldots, n-1).
\end{equation}
Note that the exponential is well defined, i.e.\ it acts as a translation of the antiholomorphic spinors, since
\begin{equation}
    \tilde{\lambda}_n \cdot \frac{\partial}{\partial \tilde{\lambda}_j}\left( \frac{\Phi_{nk}}{\Phi_{nn}}\frac{\langle k~r\rangle}{\langle n~r\rangle} \right) = 0, \qquad \forall\, j,k\in \{ 1,2, \ldots ,n-1\}.
\end{equation}

To compare \eqref{oldD} and \eqref{newD}, and to derive the consequences of the existence of both formulas, let us set all the reference spinors in \eqref{newD} to $\lambda_x=\lambda_y=\lambda_r=\lambda_{n-1}$. This gives a formula of the form
\begin{equation}\label{newD2}
    {\cal M}^{\rm MHV}_n =  \mk{s} \, e^{\frac{1}{\mk{s}}\sum_{i=1}^{n-2} \mk{S}_i\mk{A}_i} {\cal M}^{\rm MHV}_{n-1}(1,2,\ldots, n-1),
\end{equation}
where
\begin{equation}
    \mk{S}_i:=\frac{[n~i]}{\langle n~i\rangle}\frac{\langle n-1~i\rangle^2}{\langle n-1~n\rangle^2}, \qquad \mk{s}:=\sum_{i=1}^{n-2}\mk{S}_i, \qquad \mk{A}_i:=\frac{\langle n~n-1\rangle}{\langle i~n-1\rangle} \tilde{\lambda}_n \cdot \frac{\partial}{\partial \tilde{\lambda}_i} + \frac{\langle n~i\rangle}{\langle n-1~i\rangle} \tilde{\lambda}_n \cdot \frac{\partial}{\partial \tilde{\lambda}_{n-1}}.
\end{equation}
Here we have used that, with this choice of reference spinors, the prefactor in \eqref{newD} equals $\mk{s}=-\Phi_{nn}$ (its $i=n-1$ term vanishes), and that
\begin{equation}
  \sum_{i=1}^{n-2} \mk{S}_i\mk{A}_i=\sum_{j=1}^{n-2}  \frac{[n~j]}{\langle n~j\rangle}\frac{\langle j~n-1\rangle}{\langle n~n-1\rangle} \tilde{\lambda}_n \cdot \frac{\partial}{\partial \tilde{\lambda}_j}.
\end{equation}
The coefficient of $\tilde\lambda_n\cdot\partial/\partial\tilde\lambda_{n-1}$ on the left-hand side is proportional to $\sum_{i=1}^{n-2}[n~i]\ab{i~n-1}$, which vanishes by momentum conservation. For $\lambda_r=\lambda_{n-1}$ this identity is exact; a different choice of $\lambda_r$ changes the exponent by a multiple of $\sum_{j}[n~j]\,\tilde\lambda_n\cdot\partial/\partial\tilde\lambda_j$, a Lorentz generator that annihilates ${\cal M}^{\rm MHV}_{n-1}$.
Written in the same notation, \eqref{oldD} becomes
\begin{equation}\label{oldD2}
   {\cal M}^{\rm MHV}_n =  \sum_{i=1}^{n-2}  \mk{S}_i \, e^{\mk{A}_i} {\cal M}^{\rm MHV}_{n-1}(1,2,\ldots, n-1).
\end{equation}

The forms \eqref{oldD2} and \eqref{newD2} suggest a probabilistic interpretation of the operators acting on the $(n-1)$-point amplitude. Defining weights $p_i:= \mk{S}_i/\mk{s}$, which sum to one (they are complex, so the analogy is formal; only $\sum_i p_i=1$ is used), and $\langle X\rangle:=\sum_{i}p_i X_i$, \eqref{oldD2} and \eqref{newD2} become
\begin{equation}
    {\cal M}^{\rm MHV}_n = \mk{s} \langle e^{\mk{A}} \rangle {\cal M}^{\rm MHV}_{n-1}(1,2,\ldots, n-1), \qquad {\cal M}^{\rm MHV}_n = \mk{s}\, e^{\langle \mk{A}\rangle} {\cal M}^{\rm MHV}_{n-1}(1,2,\ldots, n-1).
\end{equation}
One immediate consequence is that the $(n-1)$-point amplitude is annihilated by
\begin{equation}
    \left( \langle e^{\mk{A}} \rangle  - e^{\langle \mk{A}\rangle} \right) {\cal M}^{\rm MHV}_{n-1}(1,2,\ldots, n-1) = 0.
\end{equation}
All the $\mk{A}_i$ commute with one another and with the $p_i$, since the latter depend on the $\tilde\lambda_j$ only through $[n~j]$. Moreover, under $\tilde\lambda_n\to t\,\tilde\lambda_n$ the $p_i$ are invariant while $\mk{A}_i\to t\,\mk{A}_i$. Since \eqref{oldD2} and \eqref{newD2} hold for any $\tilde\lambda_n$, expanding in $t$ shows that $\langle \mk{A}^m \rangle - \langle\mk{A}\rangle^m$ annihilates the amplitude for every $m$ (trivially for $m=0,1$). From this it follows that all the central moments also annihilate the amplitude,
\begin{equation}\label{central-moments}
   \langle \left(\mk{A}-\langle\mk{A}\rangle\right)^m\rangle\, {\cal M}^{\rm MHV}_{n-1}(1,2,\ldots, n-1) = 0, \qquad m\geq 1,
\end{equation}
since, by the binomial expansion,
\begin{equation}
   \langle \left(\mk{A}-\langle\mk{A}\rangle\right)^m\rangle\, {\cal M}^{\rm MHV}_{n-1}=\sum_{k=0}^{m}\binom{m}{k}\left(-\langle\mk{A}\rangle\right)^{m-k}\langle\mk{A}^k\rangle\,{\cal M}^{\rm MHV}_{n-1}=\left(\langle\mk{A}\rangle-\langle\mk{A}\rangle\right)^m{\cal M}^{\rm MHV}_{n-1}.
\end{equation}
The case $m=1$ is trivial, so the first non-trivial condition arises at $m=2$.
The $m=2$ condition can be written in a suggestive form. Since $\langle(\mk{A}-\langle\mk{A}\rangle)^2\rangle=\frac{1}{2\mk{s}^2}\sum_{i,j}\mk{S}_i\mk{S}_j(\mk{A}_i-\mk{A}_j)^2$, and a short computation using the Schouten identity gives
\begin{equation}
    \mk{S}_i\mk{S}_j(\mk{A}_i-\mk{A}_j)^2=\frac{[n~i][n~j]}{\ab{n~i}\ab{n~j}\ab{n~n-1}^2}\left(\tilde\lambda_n\cdot F_{i,j,n-1}\right)^2,
\end{equation}
where $F_{ijk}=\ab{i~j}\,\partial/\partial\tilde\lambda_k+\ab{j~k}\,\partial/\partial\tilde\lambda_i+\ab{k~i}\,\partial/\partial\tilde\lambda_j$ is the collinearity operator of \cite{Witten:2003nn}, the $m=2$ condition reads
\begin{equation}
    \sum_{1\le i<j\le n-2}\frac{[n~i][n~j]}{\ab{n~i}\ab{n~j}}\left(\tilde\lambda_n\cdot F_{i,j,n-1}\right)^2{\cal M}^{\rm MHV}_{n-1}(1,2,\ldots, n-1)=0,
\end{equation}
for arbitrary $\lambda_n$ and $\tilde\lambda_n$. Each operator $\tilde\lambda_n\cdot F_{i,j,n-1}$ preserves momentum conservation, as do all central moments, which only involve differences $\mk{A}_i-\mk{A}_j$. The individual terms in the sum do not annihilate the amplitude. We leave a more detailed study of these central moments for future research.

\section{Single-trace Einstein--Yang--Mills Amplitudes}\label{sec:EYM}

We expect our construction to be applicable in various other set-ups. As an example, we show how to use it to construct single-trace Einstein--Yang--Mills (EYM) amplitudes.

Let $m_{g}$ and $m_{h}$ be the numbers of gluons and gravitons respectively, and $n=m_{g}+m_{h}$. Single-trace MHV partial amplitudes with two negative-helicity gluons, $p^-$ and $q^-$, are given by (see e.g. \cite{Du:2016wkt}) 
\begin{equation}\label{EYM-MHV}
    A^{\rm MHV:EYM}_{n}(1^g,\ldots ,m_g^g;1^h,\ldots ,m_h^h)=(-1)^{m_h}\frac{\langle p~ q\rangle^4}{\langle 1~ 2\rangle\langle 2~ 3\rangle\cdots \langle m_g~ 1\rangle}\,{\det}\,\Phi_{H},
\end{equation}
where the labels in the Parke--Taylor factor refer to the gluons, and $\Phi_{H}$ is the $m_h\times m_h$ submatrix of the $n$-particle Hodges matrix whose rows and columns correspond to the gravitons. Its diagonal entries still involve sums over all $n$ particles. For $m_g\geq 3$ one has $m_h\leq n-3$, so $\Phi_{H}$ is generically non-singular and no reduced determinant is needed. The sign $(-1)^{m_h}$ plays the same role as $(-1)^{n+1}$ in \eqref{Hodges}: with it, the soft limit of a positive-helicity graviton is governed by the standard factor \eqref{Weinberg}.

\paragraph{Removing a graviton.} Let $h$ be one of the gravitons, and apply the deformation of Section~\ref{sec:gravity} with $h$ in the role of particle $n$, shifting the antiholomorphic spinors of all other particles, gluons included,
\begin{equation}\label{magic-c-EYM}
  \widehat{\tilde\lambda}_a = \tilde\lambda_a+c_a\tilde\lambda_{h}, \qquad c_a = -\frac{\Phi_{ha}}{\Phi_{hh}}\frac{\ab{a~r}}{\ab{h~r}}, \qquad a\neq h.
\end{equation}
The argument of Section~\ref{sec:explicit} goes through unchanged. The off-diagonal entries of the Schur complement of $\Phi_{hh}$ in $\Phi_H$ are those of the hatted graviton block, and the identity used for the diagonal entries only involves $\sum_{a\neq h}\Phi_{ha}\ab{a\,x}\ab{a\,y}=-\Phi_{hh}\ab{h\,x}\ab{h\,y}$, a sum over all particles. Since the Parke--Taylor factor depends only on holomorphic spinors, it is unaffected, and
\begin{equation}\label{EYM-Final}
   A^{\rm MHV:EYM}_{n} = {\cal S}^{(h,+)}\,\widehat{A}^{\rm MHV:EYM}_{n-1}, \qquad {\cal S}^{(h,+)} =-\Phi_{hh}= \sum_{a\neq h}\frac{[h~a]}{\langle h~a\rangle} \frac{\langle a~x\rangle\langle a~y\rangle}{\langle h~x\rangle\langle h~y\rangle},
\end{equation}
where $\widehat{A}^{\rm MHV:EYM}_{n-1}$ is the amplitude with graviton $h$ removed, evaluated on the hatted kinematics \eqref{magic-c-EYM}.

\paragraph{Removing a gluon.} The same deformation with a gluon $g$ in the role of particle $n$ does not lead to a single-term recursion. However, if one first removes all gravitons, then the left over amplitude is the standard Parke-Taylor amplitude and the usual Yang-Mills recursion works. More explicitly,
\begin{equation}\label{EYM-Final-Gluons}
   A^{\rm MHV:EYM}_{n} = {\cal S}^{(h_1,+)}{\cal S}^{(h_2,+)}\cdots {\cal S}^{(h_{m_h},+)}\,\widehat{A}^{\rm \; MHV:YM}_{m_g},
\end{equation}
Now the gluons can be removed using the Yang--Mills formula \eqref{soft-factor-YM}.

\section{Discussions and Future Directions}\label{sec:discussion}

In this work we have introduced a single-term recursion relation for MHV graviton amplitudes that shares the structural properties of the well-known Yang--Mills formula. One of the interesting features of the Yang--Mills formula is that particles can be ``removed'' in any order. In other words, one can write
\begin{equation}
    A^{\rm MHV}_n = {\cal S}_{\pi_1}{\cal S}_{\pi_2}\cdots {\cal S}_{\pi_{n-3}}A^{\rm MHV}_3(\widehat{\pi_{n-2}},\widehat{\pi_{n-1}},\widehat{\pi_{n}}),
\end{equation}
where $\pi$ is any permutation of the $n$ labels such that the negative-helicity particles are among the last three. Here ${\cal S}_{a}$ is the factor that removes particle $a$: if, at that stage, $a$ sits between $b$ and $c$ in the colour ordering, then ${\cal S}_a=\ab{b~c}/(\ab{b~a}\ab{a~c})$. For example,
\begin{equation}
    A^{\rm MHV}(1,2,3,4,5,6) = {\cal S}_4{\cal S}_2{\cal S}_1A^{\rm MHV}(\hat{3},\hat{5},\hat{6}) 
\end{equation}
with 
\begin{equation}
{\cal S}_4 =\frac{\langle 3~5\rangle}{\langle 3~4\rangle\langle 4~5\rangle},\qquad   {\cal S}_2 =\frac{\langle 1~3\rangle}{\langle 1~2\rangle\langle 2~3\rangle}, \qquad 
{\cal S}_1 =\frac{\langle 6~3\rangle}{\langle 6~1\rangle\langle 1~3\rangle}.
\end{equation}
This freedom in the decomposition, and the structure of the soft factors, matches that of the triangulations of an $n$-gon, and hints at the fact that the MHV amplitude is related to a geometric object.

We now have a formula of the same form for gravity,
\begin{equation}
    M^{\rm MHV}_n = {\cal S}_{\pi_1}{\cal S}_{\pi_2}\cdots {\cal S}_{\pi_{n-3}}M^{\rm MHV}_3(\widehat{\pi_{n-2}},\widehat{\pi_{n-1}},\widehat{\pi_{n}}),
\end{equation}
with the same condition on $\pi$. Here each soft factor is evaluated on the kinematics produced by the steps to its left, so that the factors act on everything to their right. Unlike Yang--Mills, each soft factor requires the new particle to interact with all previous particles, reflecting the absence of colour ordering for gravitons. However, a geometric interpretation seems to present itself, in which the MHV graviton amplitude is a ``volume''. Of course, Hodges' formula, which uses a determinant, is the main hint that there could be a geometric interpretation. We leave these questions for future research.

Other interesting directions are the application to sectors beyond MHV and the development of on-shell diagram interpretations. We now present some preliminary observations in each direction.

\subsection{Beyond MHV}

Shortly after Hodges' formula for MHV amplitudes was introduced, a generalization to other sectors using degree $d=k-1$ maps into twistor space was found \cite{Cachazo:2012kg,Cachazo:2012pz}. The N$^{k-2}$MHV formulas for graviton amplitudes are built with matrices that have a similar structure to Hodges', so we would like to use our recursion in this more general setting. However, as we will show, the generic existence of multiple solutions prevents us from obtaining a full inverse-soft recursion as in the MHV case.

Assuming homogeneous coordinates
$\sigma_a=s_a(u_a,1)$, the CSM formula
for \(\mathrm{N}^{k-2}\mathrm{MHV}\) amplitudes in
\(\mathcal{N}=8\) supergravity is given by
\begin{equation} \label{gen_amp}
M_n^{(k=d+1)}
=
\int d\mathcal{M}_{n,d}\,
\lvert\Phi\rvert'\,\lvert\widetilde{\Phi}\rvert'
\prod_{a=1}^{n}
\delta^2\!(
  \lambda_a-s_a^d\sum_{m=0}^{d}\rho_m u_a^m
)
\prod_{m=0}^{d}
\delta^2\!(\sum_{a=1}^{n}s_a^d u_a^m\tilde{\lambda}_a)
\delta^8\!(\sum_{a=1}^{n}s_a^d u_a^m\eta_a),
\end{equation}
where $\eta_a$ is the corresponding eight-component Grassmann variable and the measure is given
by
\begin{equation}
\mathrm{d}\mathcal{M}_{n,d}
=
\frac{1}{\operatorname{vol}\mathrm{GL}(2,\mathbb{C})}
\prod_{m=0}^{d}d^2\rho_m
\prod_{a=1}^{n}
du_a\,ds_a\,s_a.
\end{equation}
The reduced determinants $\lvert\Phi\rvert'$ and $\lvert\widetilde{\Phi}\rvert'$ are generalizations of Hodges' MHV determinant:
\begin{equation}\label{general_phi}
\Phi_{ij}=
\begin{cases}
\dfrac{\langle i~j\rangle}{(i~j)}
 & \text{if } i\ne j,
\\
-\displaystyle\sum_{k\ne i}\Phi_{ik}
  \displaystyle\prod_{\ell_1=0}^{n-d-2}\dfrac{(j~p_{\ell_1})}{(i~p_{\ell_1})}
  \dfrac{\prod_{\ell_2\ne i}(i~\ell_2)}
       {\prod_{\ell_3\ne j}(j~\ell_3)} & \text{if } i=j
\end{cases}
\end{equation}
and
\begin{equation} \label{general_phitilde}
\widetilde{\Phi}_{ij}=
\begin{cases}
\dfrac{[i~j]}{(i~j)}
& \text{if } i\ne j,
\\
-\displaystyle\sum_{k\ne i}\widetilde{\Phi}_{ik}
  \displaystyle\prod_{\ell=0}^{d}\dfrac{(k~p_\ell)}{(i~p_\ell)} & \text{if } i=j,
\end{cases}
\end{equation}
where $(i~j)=\sigma_i^1\sigma_j^2-\sigma_i^2\sigma_j^1
=s_i s_j(u_i-u_j)$ and $p_\ell$ is a reference point on $\mathbb{CP}^1$. Then, letting $\Phi_{\text{red}}$ be the non-singular matrix obtained by removing any $n-d$ rows and columns of $\Phi$, we can define 
\begin{equation}
\lvert\Phi\rvert'
:=
\frac{\det(\Phi_{\mathrm{red}})}
     {\lvert r_1\cdots r_d\rvert\,
      \lvert c_1\cdots c_d\rvert},
\end{equation}
where $r_1...r_d$ and $c_1...c_d$ correspond to the preserved rows and columns, respectively. Similarly, letting $\tilde{\Phi}_{\text{red}}$ be the non-singular matrix obtained by removing any $d+2$ rows and columns of $\tilde{\Phi}$, we can define
\begin{equation}
\lvert\widetilde{\Phi}\rvert'
:=
\frac{\det(\widetilde{\Phi}_{\mathrm{red}})}
     {\lvert\tilde r_1\cdots\tilde r_{d+2}\rvert\,
      \lvert\tilde c_1\cdots\tilde c_{d+2}\rvert},
\end{equation}
where in this case $\tilde r_1...\tilde r_{d+2}$ and $\tilde c_1...\tilde c_{d+2}$ correspond to the deleted rows and columns, respectively.

Proceeding in the same way as Section \ref{sec:explicit}, the Schur complements are
\begin{equation}
    \widetilde{S}_{ij} = \tilde{\Phi}_{ij}-\frac{\tilde{\Phi}_{in}\tilde{\Phi}_{nj}}{\tilde{\Phi}_{nn}}
    = \frac{1}{(i~j)}\left([i~j]-\frac{\tilde{\Phi}_{in}}{\tilde{\Phi}_{nn}}\frac{(i~j)}{(n~j)}[n~j]\right)
\end{equation}
and
\begin{equation}
    S_{ij} = \Phi_{ij}-\frac{\Phi_{in}\Phi_{nj}}{\Phi_{nn}}
    = \frac{1}{(i~j)}\left(\ab{i~j}-\frac{\Phi_{in}}{\Phi_{nn}}\frac{(i~j)}{(n~j)}\ab{n~j}\right),
\end{equation}
so we can define
\begin{equation} \label{gen_shift_tilde}
    \widehat{\tilde\lambda}_i=\tilde\lambda_i-\frac{\tilde{\Phi}_{in}}{\tilde{\Phi}_{nn}}\frac{(i~r)}{(n~r)}\tilde\lambda_n
\end{equation}
for $\widetilde{S}$ and
\begin{equation} \label{gen_shift}
    \widehat{\lambda}_i=\lambda_i-\frac{\Phi_{in}}{\Phi_{nn}}\frac{(i~r)}{(n~r)}\lambda_n
\end{equation}
for $S$. After performing similar manipulations to those in the MHV case, we find that the Schur complements become
\begin{align}
S_{ij}&=
\frac{\langle \hat{i}~\hat{j}\rangle}{(i~j)}, \qquad i\ne j,
\\
S_{ii}&=-\sum_{k\ne i}\frac{\langle \hat{i}~\hat{k}\rangle}{(i~k)}
  \prod_{\ell_1=0}^{n-d-2}\dfrac{(j~p_{\ell_1})}{(i~p_{\ell_1})}
  \dfrac{\prod_{\ell_2\ne i}(i~\ell_2)}
       {\prod_{\ell_3\ne j}(j~\ell_3)}
\end{align}
and
\begin{align}
\widetilde{S}_{ij}&=
\frac{[\hat{i}~\hat{j}]}{(i~j)}, \qquad i\ne j,
\\
\widetilde{S}_{ii}&=-\sum_{j\ne i}\frac{[\hat{i}~\hat{j}]}{(i~j)}
  \prod_{\ell=0}^{d}\frac{(j~p_\ell)}{(i~p_\ell)},
\end{align}
matching the forms of the original matrices \eqref{general_phi} and \eqref{general_phitilde} but with shifted kinematics, so $\Phi$ and $\widetilde{\Phi}$ can each be iteratively reduced in the same way as Hodges' matrix.

However, while $S^{(\text{MHV})}$ can be interpreted as Hodges' matrix of an $(n-1)$-point MHV amplitude, it is unclear whether there is an analogous interpretation for the pair $S\tilde S$, or for either matrix individually. Although the Schur complements have the form of lower-point matrices, the shifted spinors still depend on the solution $(s,u)$ of the $n$-point constraints. Consequently, the reduced expression is still summed over $\mathcal N_{n,d}$ higher-point solutions, while a true $(n-1)$-point amplitude at fixed generic shifted kinematics would instead be summed over $\mathcal N_{n-1,d}$ solutions of its own constraints. When $\mathcal N_{n,d}>\mathcal N_{n-1,d}$, no single generic choice of $(n-1)$-point kinematics can yield a one-to-one correspondence between the two solution sets. Thus, an inverse-soft recursion would require an additional prescription for reconstructing the higher-point amplitude from lower-point data. We leave the development of this prescription to future work.

\subsection{Towards an On-Shell Diagram Formulation}

The inverse soft construction in Yang--Mills theory admits a natural representation in terms of on-shell diagrams (see \cite{Arkani-Hamed:2012zlh} for a review). In this section we first rederive it using BCFW bridges and then discuss how the same approach might be applied to gravity amplitudes.

The first step is to attach a BCFW bridge to particles $\nm$ and $n$, which gives
\begin{equation*}
  \diagramOne
  \;=\;
  \int \frac{dz_{\nm}}{z_{\nm}}\,
  A_n\big(\lt_{\nm} - z_{\nm}\lt_n,\;\; \lambda_n + z_{\nm}\lambda_{\nm}\big),
\end{equation*}
where only the deformed spinors are displayed as arguments of the amplitude. Adding a second bridge, this time on particles $n$ and $1$, leads to an integral over two variables,
\begin{equation*}
  \diagramTwo
  \;=\;
  \begin{aligned}[c]
    &\int \frac{dz_1}{z_1} \int \frac{dz_{\nm}}{z_{\nm}}\,
     A_n\big(\lt_1 - z_1\lt_n,\;\; \lt_{\nm} - z_{\nm}\lt_n,\\
    &\hspace{8.5em} \lambda_n + z_1\lambda_1 + z_{\nm}\lambda_{\nm}\big).
  \end{aligned}
\end{equation*}
For an MHV amplitude, the only $z$-dependent poles of the integrand are located at $\ab{1~n(z)}=0$ and $\ab{\nm~n(z)}=0$, where $\lambda_n(z)\equiv\lambda_n + z_1\lambda_1 + z_{\nm}\lambda_{\nm}$.

Choosing the contours $|z_1|=\epsilon$ and $|z_{\nm}|=\epsilon$ simply returns the original amplitude. If we instead deform them so that they enclose the poles at $\ab{1~n(z)}=0$ and $\ab{\nm~n(z)}=0$, the residues force $\lambda_n(z_1^*,z_{\nm}^*)=0$. As a result, the momentum flowing from the blob into the first black vertex vanishes and the corresponding line can be removed. The black vertex left behind is bivalent and can also be removed, which produces the familiar inverse soft picture,
\begin{equation*}
  \diagramThree
  \;=\;
  \frac{\ab{n-1~1}}{\ab{\nm~n}\ab{n~1}}\,
  A_{n-1}\big(\lt_1 - z^*_1\lt_n,\;\; \lt_{\nm} - z^*_{\nm}\lt_n\big),
\end{equation*}
where $z_1^*$ and $z^*_{\nm}$ denote the locations of the poles.

Turning to gravity, the natural starting point is again a BCFW bridge,
\begin{equation*}
  \diagramOne
  \;=\;
  s_{\nm,n}\int \frac{dz_{\nm}}{z_{\nm}}\,
  M_n\big(\lt_{\nm} - z_{\nm}\lt_n,\;\; \lambda_n + z_{\nm}\lambda_{\nm}\big).
\end{equation*}
Note that, in contrast to Yang--Mills, a factor of $s_{\nm,n}$ now appears. A second difference is that in gravity one must add a bridge between particle $n$ and every other particle, which gives
\begin{equation*}
  \diagramAll
  \;=\;
  \int \prod_{i=1}^{n-1}\frac{dz_i}{z_i}\,s_{i,n}(z)\;
  M_n\Big(\{\lt_i - z_i\lt_n\}_{i=1}^{n-1},\;\; \lambda_n + \sum_{j=1}^{n-1}z_j\lambda_j\Big).
\end{equation*}
This on-shell diagram is tantalizingly close to the deformation needed for the recursion relation presented in this work. Two obstacles, however, remain. The first is the presence of the additional factors $s_{i,n}(z)$. The second is the need for a choice of contour that sets $z_i = -z\,c_i$, so that
\begin{equation}
    \sum_{i=1}^{n-1}z_i\lambda_i=-z\lambda_n ,
\end{equation}
and that collapses the $n-1$ integrals into a single one with measure $dz\,(1-z)^2/z$. It is not clear that such a contour exists. Our construction nevertheless suggests that it may be possible to define a novel vertex, analogous to a single-plus amplitude (the parity conjugate of the single-minus amplitudes studied in \cite{Guevara:2026qwa}), in terms of which an inverse soft factor for gravity would take the form
\begin{equation*}
  \diagramAllMerged
  \;=\;
  -\Phi_{nn}\,
  M_{n-1}\big(\{\lt_i + c_i\lt_n\}_{i=1}^{n-1}\big),
\end{equation*}
with
\begin{equation}
    c_i = -\frac{\Phi_{ni}}{\Phi_{nn}}\frac{\ab{i~r}}{\ab{n~r}} .
\end{equation}
This new vertex, depicted as a ringed black vertex in the figure, is a non-standard object that forces the $\lt$'s of all its legs to be proportional. We leave the exploration of this construction to future work.

\section*{Acknowledgements}

The authors thank Bruno Gim\'enez Umbert and Alfredo Guevara for useful comments on the drafts. We acknowledge the use of AI for proofreading and checking sign conventions in some of the formulas. Research at Perimeter Institute is supported in part by the Government of Canada through the Department of Innovation, Science and Economic Development Canada and by the Province of Ontario through the Ministry of Colleges and Universities. HD was supported by the Fields -- Principles of Intelligence Mathematics for AI safety postdoctoral fellowship.

\bibliographystyle{JHEP}
\bibliography{references}

@article{Parke:1986gb,
    author = "Parke, Stephen J. and Taylor, T. R.",
    title = "{An Amplitude for $n$ Gluon Scattering}",
    reportNumber = "FERMILAB-PUB-86-042-T",
    doi = "10.1103/PhysRevLett.56.2459",
    journal = "Phys. Rev. Lett.",
    volume = "56",
    pages = "2459",
    year = "1986"
}

@article{Witten:2003nn,
    author = "Witten, Edward",
    title = "{Perturbative gauge theory as a string theory in twistor space}",
    eprint = "hep-th/0312171",
    archivePrefix = "arXiv",
    doi = "10.1007/s00220-004-1187-3",
    journal = "Commun. Math. Phys.",
    volume = "252",
    pages = "189--258",
    year = "2004"
}

@article{Hodges:2012ym,
    author = "Hodges, Andrew",
    title = "{A simple formula for gravitational MHV amplitudes}",
    eprint = "1204.1930",
    archivePrefix = "arXiv",
    primaryClass = "hep-th",
    month = "4",
    year = "2012"
}

@article{Guevara:2025tsm,
    author = "Guevara, Alfredo and Himwich, Elizabeth and Miller, Noah",
    title = "{Generating Hodges' Graviton MHV Formula with an $Lw_{1+\infty}$ Ward Identity}",
    eprint = "2506.05460",
    archivePrefix = "arXiv",
    primaryClass = "hep-th",
    month = "6",
    year = "2025"
}

@article{Cheung:2012jz,
    author = "Cheung, Clifford",
    title = "{Gravity Amplitudes from n-Space}",
    eprint = "1207.4458",
    archivePrefix = "arXiv",
    primaryClass = "hep-th",
    doi = "10.1007/JHEP12(2012)057",
    journal = "JHEP",
    volume = "12",
    pages = "057",
    year = "2012"
}

@article{Bern:1998sv,
    author = "Bern, Z. and Dixon, Lance J. and Perelstein, M. and Rozowsky, J. S.",
    title = "{Multileg one loop gravity amplitudes from gauge theory}",
    eprint = "hep-th/9811140",
    archivePrefix = "arXiv",
    reportNumber = "SLAC-PUB-7992, UCLA-98-TEP-28, UFIFT-HEP-98-33",
    doi = "10.1016/S0550-3213(99)00029-2",
    journal = "Nucl. Phys. B",
    volume = "546",
    pages = "423--479",
    year = "1999"
}

@article{Nguyen:2009jk,
    author = "Nguyen, Dung and Spradlin, Marcus and Volovich, Anastasia and Wen, Congkao",
    title = "{The Tree Formula for MHV Graviton Amplitudes}",
    eprint = "0907.2276",
    archivePrefix = "arXiv",
    primaryClass = "hep-th",
    reportNumber = "BROWN-HET-1584",
    doi = "10.1007/JHEP07(2010)045",
    journal = "JHEP",
    volume = "07",
    pages = "045",
    year = "2010"
}

@article{Elvang:2007sg,
    author = "Elvang, Henriette and Freedman, Daniel Z.",
    title = "{Note on graviton MHV amplitudes}",
    eprint = "0710.1270",
    archivePrefix = "arXiv",
    primaryClass = "hep-th",
    reportNumber = "MIT-CTP-3880",
    doi = "10.1088/1126-6708/2008/05/096",
    journal = "JHEP",
    volume = "05",
    pages = "096",
    year = "2008"
}

@article{Berends:1988zp,
    author = "Berends, Frits A. and Giele, W. T. and Kuijf, H.",
    title = "{On relations between multi - gluon and multigraviton scattering}",
    reportNumber = "PRINT-88-0540 (LEIDEN)",
    doi = "10.1016/0370-2693(88)90813-1",
    journal = "Phys. Lett. B",
    volume = "211",
    pages = "91--94",
    year = "1988"
}

@article{Britto:2004ap,
    author = "Britto, Ruth and Cachazo, Freddy and Feng, Bo",
    title = "{New recursion relations for tree amplitudes of gluons}",
    eprint = "hep-th/0412308",
    archivePrefix = "arXiv",
    doi = "10.1016/j.nuclphysb.2005.02.030",
    journal = "Nucl. Phys. B",
    volume = "715",
    pages = "499--522",
    year = "2005"
}

@article{Britto:2005fq,
    author = "Britto, Ruth and Cachazo, Freddy and Feng, Bo and Witten, Edward",
    title = "{Direct proof of tree-level recursion relation in Yang-Mills theory}",
    eprint = "hep-th/0501052",
    archivePrefix = "arXiv",
    doi = "10.1103/PhysRevLett.94.181602",
    journal = "Phys. Rev. Lett.",
    volume = "94",
    pages = "181602",
    year = "2005"
}

@article{Hodges:2011wm,
    author = "Hodges, Andrew",
    title = "{New expressions for gravitational scattering amplitudes}",
    eprint = "1108.2227",
    archivePrefix = "arXiv",
    primaryClass = "hep-th",
    doi = "10.1007/JHEP07(2013)075",
    journal = "JHEP",
    volume = "07",
    pages = "075",
    year = "2013"
}

@article{Risager:2005vk,
    author = "Risager, Kasper",
    title = "{A Direct proof of the CSW rules}",
    eprint = "hep-th/0508206",
    archivePrefix = "arXiv",
    doi = "10.1088/1126-6708/2005/12/003",
    journal = "JHEP",
    volume = "12",
    pages = "003",
    year = "2005"
}

@article{poloni2010note,
  title={A note on the O (n)-storage implementation of the GKO algorithm and its adaptation to Trummer-like matrices},
  author={Poloni, Federico},
  journal={Numerical Algorithms},
  volume={55},
  number={1},
  pages={115--139},
  year={2010},
  publisher={Springer}
}

@article{Cachazo:2012kg,
    author = "Cachazo, Freddy and Skinner, David",
    title = "{Gravity from Rational Curves in Twistor Space}",
    eprint = "1207.0741",
    archivePrefix = "arXiv",
    primaryClass = "hep-th",
    doi = "10.1103/PhysRevLett.110.161301",
    journal = "Phys. Rev. Lett.",
    volume = "110",
    number = "16",
    pages = "161301",
    year = "2013"
}

@article{Cachazo:2012pz,
    author = "Cachazo, Freddy and Mason, Lionel and Skinner, David",
    title = "{Gravity in Twistor Space and its Grassmannian Formulation}",
    eprint = "1207.4712",
    archivePrefix = "arXiv",
    primaryClass = "hep-th",
    doi = "10.3842/SIGMA.2014.051",
    journal = "SIGMA",
    volume = "10",
    pages = "051",
    year = "2014"
}

@article{Guevara:2026qwa,
    author = "Guevara, Alfredo and Lupsasca, Alexandru and Skinner, David and Strominger, Andrew and Weil, Kevin",
    title = "{Single-minus graviton tree amplitudes are nonzero}",
    eprint = "2603.04330",
    archivePrefix = "arXiv",
    primaryClass = "hep-th",
    month = "3",
    year = "2026"
}

@book{Arkani-Hamed:2012zlh,
    author = "Arkani-Hamed, Nima and Bourjaily, Jacob L. and Cachazo, Freddy and Goncharov, Alexander B. and Postnikov, Alexander and Trnka, Jaroslav",
    title = "{Grassmannian Geometry of Scattering Amplitudes}",
    eprint = "1212.5605",
    archivePrefix = "arXiv",
    primaryClass = "hep-th",
    reportNumber = "PUPT-2435",
    doi = "10.1017/CBO9781316091548",
    isbn = "978-1-107-08658-6, 978-1-316-57296-2",
    publisher = "Cambridge University Press",
    month = "4",
    year = "2016"
}

@article{Du:2016wkt,
    author = "Du, Yi-Jian and Teng, Fei and Wu, Yong-Shi",
    title = "{Direct Evaluation of $n$-point single-trace MHV amplitudes in 4d Einstein-Yang-Mills theory using the CHY Formalism}",
    eprint = "1608.00883",
    archivePrefix = "arXiv",
    primaryClass = "hep-th",
    doi = "10.1007/JHEP09(2016)171",
    journal = "JHEP",
    volume = "09",
    pages = "171",
    year = "2016"
}

@article{He:2014bga,
    author = "He, Song and Huang, Yu-tin and Wen, Congkao",
    title = "{Loop Corrections to Soft Theorems in Gauge Theories and Gravity}",
    eprint = "1405.1410",
    archivePrefix = "arXiv",
    primaryClass = "hep-th",
    reportNumber = "QMUL-PH-14-12",
    doi = "10.1007/JHEP12(2014)115",
    journal = "JHEP",
    volume = "12",
    pages = "115",
    year = "2014"
}

@article{Cachazo:2014fwa,
    author = "Cachazo, Freddy and Strominger, Andrew",
    title = "{Evidence for a New Soft Graviton Theorem}",
    eprint = "1404.4091",
    archivePrefix = "arXiv",
    primaryClass = "hep-th",
    month = "4",
    year = "2014"
}

@article{Elvang:2008vz,
    author = "Elvang, Henriette and Freedman, Daniel Z. and Kiermaier, Michael",
    title = "{Proof of the MHV vertex expansion for all tree amplitudes in N=4 SYM theory}",
    eprint = "0811.3624",
    archivePrefix = "arXiv",
    primaryClass = "hep-th",
    reportNumber = "MIT-CTP-4000, UUITP-26-08",
    doi = "10.1088/1126-6708/2009/06/068",
    journal = "JHEP",
    volume = "06",
    pages = "068",
    year = "2009"
}

\end{document}